\documentclass[aps,prd,twocolumn,10pt,nofootinbib,superscriptaddress,preprintnumbers,floatfix]{revtex4-1}
\pdfoutput=1
\usepackage{amsfonts, amssymb, amsmath}
\usepackage{mathrsfs}
\usepackage{tikz}
\usepackage[table]{}
\usepackage{empheq}
\usepackage{latexsym,amsfonts,amsmath,amssymb,dsfont} 
\usepackage{amsthm}
\usepackage{mathtools}
\usepackage{physics}

\usepackage{yhmath}

\usepackage{textcomp}

\usepackage[colorlinks=true
,urlcolor=blue
,anchorcolor=blue
,citecolor=blue
,filecolor=blue
,linkcolor=blue
,menucolor=blue
,linktocpage=true
]{hyperref}

\usepackage[utf8]{inputenc}
\usepackage{xcolor}
\usepackage{enumitem}
\usepackage{ulem}
\usepackage{tcolorbox}
\definecolor{MyOrange}{RGB}{230,120,20}
\definecolor{MyBlue}{RGB}{72,146,212}
\definecolor{MyGreen}{RGB}{65,155,110}

\usepackage{tikz} 

\usepackage{graphicx}
\definecolor{shadecolor}{rgb}{0.90,0.90,0.90}
\graphicspath{{./Figures/}}

\newcommand{\be}{\begin{equation}}
\newcommand{\ee}{\end{equation}}

\newcommand{\bea}{\begin{eqnarray}}
\newcommand{\eea}{\end{eqnarray}}  

\renewcommand{\Tr}{\textrm{Tr}}

\newcommand{\CH}{\mathcal{H}}
\newcommand{\CN}{\mathcal{N}}

\newcommand{\IZ}{\mathbb{Z}}
\newcommand{\IR}{\mathbb{R}}

\newcommand{\ndt}{\noindent}

\newcommand{\p}{\partial}
\newcommand{\zbar}{\overline{z}}

\newcommand{\fugN}{p}

\DeclareMathOperator*{\Ber}{Ber}

\begin{document}

\title{Giant graviton expansion from extended AdS$_5$ giants}

\author{Eoin Dowd}
\email{eoin.dowd@kcl.ac.uk}

\author{Sameer Murthy}
\email{sameer.murthy@kcl.ac.uk}
\affiliation{Department of Mathematics, King's 
College London,
WC2R 2LS, United Kingdom}

\author{Anton Nedelin}
\email{anton.nedelin@gmail.com}
\affiliation{Department of Mathematics, King's College London,
WC2R 2LS, United Kingdom}
\affiliation{Nevis Wealth Technology, 
107 Cheapside, London, EC2V 6DN, United Kingdom}

\begin{abstract}
The Giant Graviton Expansion (GGE) is a type of  formula for partition functions of gauge theories that
suggests a bulk interpretation in terms of
D-branes in the holographic dual string theory. 
A general formula for the GGE for any unitary matrix model with purely double-trace interactions 
was given in \href{https://arxiv.org/abs/2202.06897}{2202.06897}.
We show how this GGE for the $\frac12$-BPS index of~$\mathcal{N}=4$ super Yang--Mills theory can be 
derived from dual D5-branes in AdS$_5\times S^5$.
The D5-branes extend in the radial direction of AdS$_5$, and appear in mutually BPS pairs~D5$^\pm$, 
with oriented macroscopic  strings connecting them. This gives a stable, physical realization of the 
brane/anti-brane idea of Vafa. 
The fluctuation spectrum on a collection of such pairs of D5$^\pm$-branes gives rise to a super-unitary matrix model, 
whose single-letter trace agrees precisely with that predicted by the GGE. 
The remaining part of the GGE, which is a Berezinian of the super-unitary matrix, arises from 
insertions of boundary D3-branes in the D5-brane theory via the Hanany--Witten effect. 
\end{abstract}

\maketitle

%%%%%%%%%%%%%%%%%%%%%%%%%%%%%%%%%%%%%

\section*{Introduction}

It has become clear, yet again in recent years, that in order to harness the power of holography 
to explain quantum effects in gravity, we need to go beyond the strict large-$N$ limit, and 
gain control over gauge theories at large but finite rank~\cite{Witten:2021unn,Liu:2025ikq,Kudler-Flam:2026nzz}. 
The Giant Graviton Expansion (GGE) is a certain type of formula
for thermal-type partition functions of gauge theories~\cite{Imamura:2021ytr, Gaiotto:2021xce, Murthy:2022ien}, 
which provides such a controlled window into holography at finite~$N$. 

Consider a gauge theory at rank~$N$ with Hilbert space~$\CH_N$ and a conserved 
global charge~$H$. The simplest GGE expresses the thermal-type trace~$Z_N(q) = \Tr_{\CH_N} \, q^H$ 
as an infinite series $Z_N(q) = Z_\infty(q) \sum_{m=0}^\infty g_N^{(m)} (q)$, 
with~$g_N^{(m)}$ itself an infinite series in~$q$ starting at~$q^{mN}$.
This type of formula leads to an intriguing interpretation in the holographically dual string 
theory on AdS space with~$N$ units of flux. 
The overall multiplicative factor~$Z_\infty(q)$ captures the fluctuations of the graviton gas 
in AdS space~\cite{Sundborg:1999ue,Aharony:2003sx}. 
Since the D-brane tension scales as~{$g_s^{-1} \sim N$}, the factor~$q^{mN}$ indicates the 
ground state contribution of~$m$ wrapped branes, i.e.~giant gravitons in AdS 
space~\cite{McGreevy:2000cw,Grisaru:2000zn}. 

The full GGE is interpreted, as $g_s \to 0$, as a sum over all configurations and numbers of branes, 
with the series~$g_N^{(m)}$ capturing the fluctuations of~$m$ branes.
In this sense, the GGE can be regarded as originating from an open-string theory, 
thus giving a concrete realization of the open-closed-open triality~\cite{Gopakumar:2022djw} 
in physical string theory.

More concretely, two different types of GGEs have been developed in the literature so far. 
GGEs of the first type are mainly based on numerical examples and interesting conjectures,
with well-defined analytic formulas known in special 
examples~\cite{Arai:2019xmp,Arai:2020uwd,Arai:2020qaj,Bourdier:2015wda, Imamura:2021ytr,Gaiotto:2021xce}. 
The second type of GGE is an explicit, convergent formula given in~\cite{Murthy:2022ien} 
and developed further in~\cite{Liu:2022olj,Eniceicu:2023uvd,Chen:2024cvf}, for a class of unitary matrix models
that captures the thermal-type partition functions of free gauge theories with purely adjoint matter on compact spaces. 

It is clear that a physical realization of GGEs in well-defined bulk dual string theories would 
constitute progress in giving shape to the ideas of finite-$N$ holography, as well as in
giving explicit examples of systems related by open-closed-open triality. 
In this Letter, we provide a precise bulk interpretation of the GGE of~\cite{Murthy:2022ien,Liu:2022olj,Eniceicu:2023uvd,Chen:2024cvf} 
for the simplest case of the~$\frac12$-BPS supersymmetric index of~$\CN=4$ super Yang--Mills (SYM) on~$S^3$, 
in terms of extended D5-branes in Type IIB string theory on AdS$_5 \times S^5$ with~$N$ units 
of RR 5-form flux.  
Unlike for the first type of GGE, the  factor~$q^{mN}$ in this interpretation appears due to the insertion of a 
certain non-perturbative operator on the D5-brane worldvolume rather than the ground state energy of the brane.  

We comment on three relations between our work and the literature.
Firstly, a realization of the GGE of~\cite{Murthy:2022ien} in topological string theory is given in~\cite{Budzik:2025vzr}
and developed further in~\cite{Budzik:2026vqe,Budzik:2026lky}.  
A key concept there stems from the appearance of pairs of branes and 
``anti-branes/ghost-branes/negative-branes''~\cite{Vafa:2001qf,Okuda:2006fb, Dijkgraaf:2016lym,Marino:2022rpz,Eniceicu:2023cxn} 
leading to super-matrix models. 
However, the origin and stability of the latter type of branes in physical string theory has so far remained unclear. 
In this Letter we 
explain the appearance of mutually BPS stable brane pairs in physical string theory that play 
the role of such pairs on which super-matrix models naturally arise. 

Secondly, while super-matrix theories of Chern--Simons type~\cite{Kapustin:2009cd} have 
appeared before in physical string theory~\cite{Drukker:2009hy,Mikhaylov:2014aoa}, 
the super-unitary matrix models that appear below are reductions of super Yang--Mills theories. 

Thirdly, an explicit convergent GGE of the first type for the same~$\frac12$-BPS index 
is known (see~\cite{Gaiotto:2021xce,Imamura:2021ytr} for a discussion). 
A derivation of this formula using localization of the moduli space of bulk D-branes in AdS$_5 \times S^5$ 
was given in~\cite{Eleftheriou:2023jxr,Eleftheriou:2025lac} (see also~\cite{Lee:2022vig}). 
More general theories were discussed in~\cite{Deddo:2025lfm, GonzalezLezcano:2026wje}. 
The mathematical relation between the two types of formulas was studied in~\cite{Eniceicu:2023uvd,Ezroura:2024wmp}. 
Our present work explains the physical difference between the two formulas as coming from  
D-branes wrapping compact cycles in the interior of AdS space, and D-branes extended in the radial 
direction in AdS space, respectively. This is similar in spirit to the two types of open-string duals 
of~$c \le 1$ closed-string theories arising on ZZ branes~\cite{McGreevy:2003kb,Douglas:2003up} 
and on FZZT branes~\cite{Gaiotto:2003yb}, respectively.

\section*{An explicit formula for the GGE}

The thermal-type trace over the Hilbert space of free~$U(N)$ gauge theory with adjoint matter
is characterized by the \textit{single-letter trace}~$f(q)$, which is the analogous trace over the Hilbert space
of single letters, i.e.~free fields, derivatives, and constraints~\cite{Romelsberger:2005eg,Kinney:2005ej}.
It is given by the following Unitary Matrix Model (UMM), 
\be \label{eq:INUMM}
Z^{f}_N(q) \; = \; \int\limits_{U(N)} \! \! dU \, \exp \biggl(\,\sum_{n=1}^{\infty}\frac{1}{n} \, f(q^n) \, \chi^{\text{adj}}_{N}(U^n)\biggr)  \,.
\ee
Here $dU$ is the normalized Haar measure of~$U(N)$, 
and $\chi^{\text{adj}}_{N}(U) = \Tr\, U \, \Tr\, U^{-1}$ is the adjoint character of~$U(N)$. 

The GGE for any such model was derived in~\cite{Murthy:2022ien}, and has been recast 
in a number of different interesting ways~\cite{Liu:2022olj,Eniceicu:2023uvd,Chen:2024cvf}. 
A succinct form is given by the following super-unitary matrix model~\cite{Eniceicu:2023uvd}, 
\be\label{def:supGGE}
\begin{split}
\frac{Z^{f}_N(q)}{Z^{f}_\infty(q)}  & \; = \;  \sum_{m=0}^\infty G_N^{f, (m)} (q) \,, \\ 
G_{N}^{f, (m)}(q) & \, =  \! \! \! \! \int\limits_{U(m|m)} \! \! \! \! d\breve{U} \, 
\bigl(\, \Ber\limits_{m|m} \,\breve{U}\bigr)^{N} \, 
\exp\biggl(\sum_{n=1}^\infty \frac{1}{n} f^!(q^n)\,\chi^{\text{adj}}_{m|m}(\breve{U}^n) \biggr)\,.
\end{split}
\ee
We now briefly explain the various elements of this formula.
\begin{itemize}
%$\bullet$ 
\item $d\breve{U}$ is the Haar measure associated to the supergroup~$U(m|m)$~\cite{Kimura:2023iup}.\footnote{The 
measure is fixed, up to an overall constant, by its left-right invariance under the group action of~$U(m|m)$. Unlike 
for~$U(N)$, the overall constant cannot be fixed by normalizing the volume to unity, since the Haar volume 
of~$U(m|m)$ vanishes~\cite{Voronov_2016}. The normalization $1/(m!)^2$ we use, corresponding to the 
Weyl factors of $U(m)^2$, is inherited from the GGE and agrees with the standard convention in the literature.}
%$\bullet$ 
\item 
Upon expressing the general~$U(m|m)$ super-matrix 
as~$\breve{U} = 
\begin{pmatrix}
    V & \Psi \\    \overline{\Psi} & W
\end{pmatrix}$, 
with~$V,W$ bosonic and~$\Psi,  \overline{\Psi}$ fermionic~$m \times m$ matrices, 
one has the supertrace~$\mathrm{sTr}\,\breve{U} = \Tr \, V - \Tr \, W$, and 
the adjoint character of~$U(m|m)$ is given 
by~$\chi^{\text{adj}}_{m|m}(\breve{U})= \mathrm{sTr}\,\breve{U}\;\mathrm{sTr}\,\breve{U}^{-1}$. 
%$\bullet$ 
\item The Berezinian is a generalization of the determinant to super-matrices~\cite{Kimura:2019msw,Kimura:2023iup}. 
When the fermionic matrices vanish, it is given 
by~$\mathrm{Ber}_{m|m} \,\breve{U} = \mathrm{det}_m\,V/\mathrm{det}_m\,W$. 
It is this Berezinian factor that carries the~$N$-dependence in the expansion~\eqref{def:supGGE} and 
leads to the characteristic~$(q^{mN} + \dots)$-type behavior of the $m^\text{th}$ term.\footnote{More 
precisely, for~$f(q)$ a power series of order~$\alpha$, the order of~$G_N^{f,(m)}$ is at 
least~$\alpha (mN+ m(m+1)/2)$~\cite{Murthy:2022ien}.}
%$\bullet$ 
\item The integral over the supergroup~$U(m|m)$ can be expressed as an integral over 
the eigenvalues~$\zeta_i$,~$\omega_i$, $i=1,\dots , m$,  of~$V$ and~$W$, respectively. 
The integrand is a meromorphic function of these eigenvalues, and so we need to specify 
the integration contour to fully define the integral. 
The first equation of~\eqref{def:supGGE} is reproduced 
when $|q|< |\frac{\zeta_i}{\omega_j}|<1$, for all~$i,j$.
The result is the sum of the iterated residues in the eigenvalues.
\item Finally, the single-letter trace~$f^!$ of the super-UMM~\eqref{def:supGGE} is related to the 
single letter trace~$f$ of the original UMM~\eqref{eq:INUMM} as~$\frac{1}{f^!} + \frac{1}{f}= 1$. 
This relation has been interpreted in terms of Koszul duality~\cite{Budzik:2025vzr, Budzik:2026lky}. 
\end{itemize}

Supersymmetric indices are an interesting class of thermal-like traces, 
because they are protected and the free result can be 
compared precisely to calculations at strong coupling. 
In this Letter we focus on the~$\frac12$-BPS index of~$\CN=4$ SYM, given by the trace~$\Tr_{\CH_{\frac12\text{-BPS}}} \, (-1)^F \, q^R$ 
where $R$ is a certain~$U(1)_R \subset SU(4)_R$.
The index is given by~\eqref{eq:INUMM} with the single-letter index and its dual given by 
\be \label{eq:ffshrk}
f(q)\; = \;q \quad \Longleftrightarrow \quad f^!(q) \; = \; \frac{-q}{1-q} \,.
\ee

\section*{Elements of the holographic interpretation}

It is useful to first recall how the index of~$\CN=4$ SYM theory on \textit{boundary} D3-branes wrapped on~$S^3$
reduces precisely to the UMM~\eqref{eq:INUMM}~\cite{Romelsberger:2005eg,Kinney:2005ej}. 
The basic mechanism is that the path integral of SYM on~$S^3 \times S^1_t$ that 
calculates this index localizes to flat connections, i.e.~constant modes in the Cartan subgroup of the 
holonomy~$U$ of the gauge field around the Euclidean time circle. 
%The rest of the integrand in~\eqref{eq:INUMM}, i.e.~the plethystic exponential term, 
The plethystic exponential term in~\eqref{eq:INUMM} 
arises precisely from the quadratic 1-loop determinant over the fluctuations of charged fields,
whose contribution is controlled by their single-letter trace~$f(q)$.

According to the holographic dictionary, this same index should be reproduced by the 
bulk path integral, which, in a certain regime of bulk parameters, runs over 
the moduli space of D-branes in AdS$_5$ space with~$S^3 \times S^1_t$ boundary, 
including closed+open string fluctuations, but not large deformations of the geometry. 
While this path integral is difficult to calculate in general,  supersymmetric 
localization allows us to make progress in symmetric situations. 
For the first type of GGE referred to in the introduction, 
it was shown in~\cite{Eleftheriou:2023jxr, Eleftheriou:2025lac} 
that the moduli space integral for the~$\frac12$-BPS index localizes to the so-called maximal giants, 
namely~$m$ D3-branes wrapped on~$S^3 \subset S^5$ with~$R$-charge~$mN$, 
and pinned to the center of AdS$_5$. 
It is reasonable to expect that the GGE of the second type, i.e.~\eqref{def:supGGE}, arises 
from supersymmetric localization in the bulk AdS$_5 \times S^5$ for another type of D-brane.  

Following this route leads us to a bulk mechanism for the second type of GGE~\eqref{def:supGGE}, which 
involves new physics, considerably different from that of previous works. 
The mechanism is close in spirit to the open-string field theory on extended FZZT-branes 
in Liouville theory that leads to the finite-$N$ Kontsevich matrix model~\cite{Gaiotto:2003yb}. 
We explain the three key new elements of this mechanism in this Letter, 
and postpone detailed calculations to a forthcoming publication~\cite{DowdMurthy2}. 

\vskip1mm

\noindent (i) \textit{Extended D5-branes}: 
The GGE~\eqref{def:supGGE} arises on D5-branes \textit{extended} in the radial direction 
in AdS space, whose single-letter index is given by~$f^!$. 
The clue pointing to D5-branes comes from~\eqref{eq:ffshrk}, which indicates an additional derivative in the single-letter index~$f^!$ compared to~$f$. 
Recall that the derivatives that contribute to the supersymmetric index act holomorphically on single letters
(e.g.~$\p_z$ but not~$\p_{\zbar}$). 
Since~$f$ arises on D3-branes, $f^!$ should then arise on D5-branes. 
This idea was used in~\cite{Budzik:2025vzr} in the topological string theory context.

\vskip1mm

\noindent (ii) \textit{Pairs of branes~D5$^\pm$}: 
The index receives contributions from~$m$ pairs of D5-branes, $m=0,1,2,\dots$.
Similar to how the index of~D3-branes on~$S^3$ localizes to a UMM,
the index of branes localizes on the constant Cartan modes 
of the gauge holonomies~$V$ and~$W$ on the two branes,
which are naturally identified as the bosonic parts of the super-matrix~$\breve{U}$ 
in~\eqref{def:supGGE}.  A fundamental question is to explain the origin of such pairs in 
string theory. The idea of ``brane/anti-brane pairs" in topological string theory~\cite{Vafa:2001qf} 
has been used fruitfully to give a bulk interpretation of the GGE in~\cite{Budzik:2025vzr,Budzik:2026vqe}. 
In physical string theory, related notions of ghost-branes with negative tension were 
introduced in~\cite{Okuda:2006fb}.  
However, it is not clear, a priori, how any of these notions descend from 
stable pairs of supersymmetric branes in physical string theory.  

\ndt A useful clue comes from the discussion of the GGE~\eqref{def:supGGE} in the language of the matrix model in~\cite{Chen:2024cvf}.
The~$m^\text{th}$ term is interpreted as the effect of~$m$ 
pairs of eigenvalue instantons in the matrix model. 
In particular, there is no external source at the boundary.
A natural gauge theory origin of these instantons is via 
a pair of $\frac12$-BPS Maldacena--Wilson loops~\cite{Maldacena:1998im,Rey:1998ik} around the Euclidean time circle in conjugate representations, so that 
the charge deposited at any point of the boundary is zero. 

\ndt The AdS/CFT dictionary then leads us to identify each loop on the boundary with a bulk 
D5-brane that extends in the radial direction of AdS$_5$ and ends on the loop. 
Precisely such a $\frac12$-BPS D5-brane configuration was identified in~\cite{Yamaguchi:2006tq,Gomis:2006sb}.
Our proposal is that such branes naturally appear in pairs which are mutually BPS, 
and deposit equal and opposite charges at every point on the boundary. 
The two elements of each pair, which we denote by~D5$^\pm$, 
are connected by macroscopic strings whose ends are fermionic.
The~$\IZ_2$ quantum number~$\pm$ specifies the 
endpoint charge of the oriented strings ending on their worldvolumes. 
This plays an important role in the identification of the fluctuation spectrum as a super-UMM.

\vskip1mm

\noindent (iii) \textit{The Berezinian and the grand-canonical ensemble}.
The perturbative fields carrying gauge charges under the Cartan elements of~$V$ and~$W$ give rise to 
the measure and the exponential term in the integrand of~\eqref{def:supGGE}, as usual.  
The appearance of the Berezinian, however, is subtle. 
While it formally resembles a level-$N$~1-dimensional CS term at the boundary, this is not its correct origin.
The reason is that the extended D5-brane~\cite{Yamaguchi:2006tq,Gomis:2006sb} 
has two ends in the thermal AdS$_5$ geometry~\cite{Gang:2012yr} (see Fig.~\ref{fig:Flat_BackReact_NearHor}(c)), 
and the corresponding boundary terms actually add up to zero. 
Adding further boundary terms would modify the Gauss law by introducing an additional electric charge, 
which is incompatible with the brane set-up.

\ndt What really happens is that the extension of the branes all the way to the boundary implies a change in the 
boundary behavior of the system. 
In particular, we must go beyond the near-horizon AdS$_5 \times S^5$ geometry of the boundary D3-branes and 
turn on a fugacity~$\fugN$ 
coupling to~$N$ in the grand-canonical ensemble. 
The Berezinian is then identified as a determinant insertion due to the addition of a D3-brane into the ensemble.

\section*{Extended $\frac{1}{2}$-BPS D5-branes in AdS$_5\times S^5$}

The extended $\frac12$-BPS D5-brane configuration studied 
in~\cite{Yamaguchi:2006tq, Gomis:2006sb} 
has the following properties~\cite{Pawelczyk:2000hy,Camino:2001at}. 
A single such brane wraps an~$S^4 \subset S^5$ at constant polar angle~$\chi =\chi_0\in [0,\pi]$ 
along the $S^5$, is extended in~AdS$_2 \subset$~AdS$_5$, 
and carries worldvolume electric flux along the~AdS$_2$. 
The structure in the annulus topology was discussed in~\cite{Gang:2012yr}: 
the~AdS$_2$ reaches the conformal boundary along two antipodal timelike lines 
(see Fig.~\ref{fig:Flat_BackReact_NearHor}(c)). 
In the holographic dictionary, each boundary line is identified with a $\frac{1}{2}$-BPS 
Wilson line, the two lines carrying conjugate antisymmetric representations of $U(N)$.
Electric flux enters the brane through one boundary line and exits through the other.

The dynamics of the brane is governed by the DBI-CS action. 
The CS coupling is~$2\pi \alpha'\, T_{D5} \, \int_{D5} F_2 \wedge C_4$,
where~$F_2 = \frac{1}{2\pi \alpha'} \, \cos \chi_0 \, \text{vol}(\text{AdS}_2)$
is the electric field strength\footnote{We use normalization conventions where the 
electric field strength $F_2$ appears in the DBI action as $\mathcal{L}_{DBI} 
\propto \sqrt{-\det(g+2\pi\alpha' F_2)}$, and $\text{vol}(\text{AdS}_2)$ 
is the volume form with units of the AdS$_5$-radius squared.}  on the~AdS$_2$,  
and~$C_4$ is the pullback of the background~RR four-form potential onto the~$S^4$. 
The tension of the brane~$T_{D5}$, forcing it to shrink, is balanced by an opposing electrostatic force due to 
a non-zero electric flux on the AdS$_2$.     
The resulting force balance equation leads to a stable, static configuration with constant electric 
displacement~$\frac{\delta S_{D5}}{\delta F_2}=\frac{k}{\text{Vol}(S^4)}$, 
when the following condition holds on the polar angle $\chi_0$, 
\be \label{eq:chikrel}
\chi_0 - \sin \chi_0 \cos \chi_0 \; = \; \pi \Bigl( \frac{k}{N} + c \Bigr) \,, 
\ee
with~$c$ a constant to be determined.

Since there are $N>0$ units of constant RR flux on the~$S^5$,~$C_4$ is not globally defined.
As for the Dirac monopole, 
it can be locally defined in two patches N, S
that include the north pole and south pole, respectively.
The two patches overlap in an open set which can be taken to be the sphere with both poles taken out. 
Smoothness of~$C_4$ in each patch determines the value of the constant~$c$ to be~$c_\text{N}= 0$ 
and~$c_\text{S}=1$.

\begin{figure}[h!]
    \centering
    \includegraphics[width=0.9\linewidth]{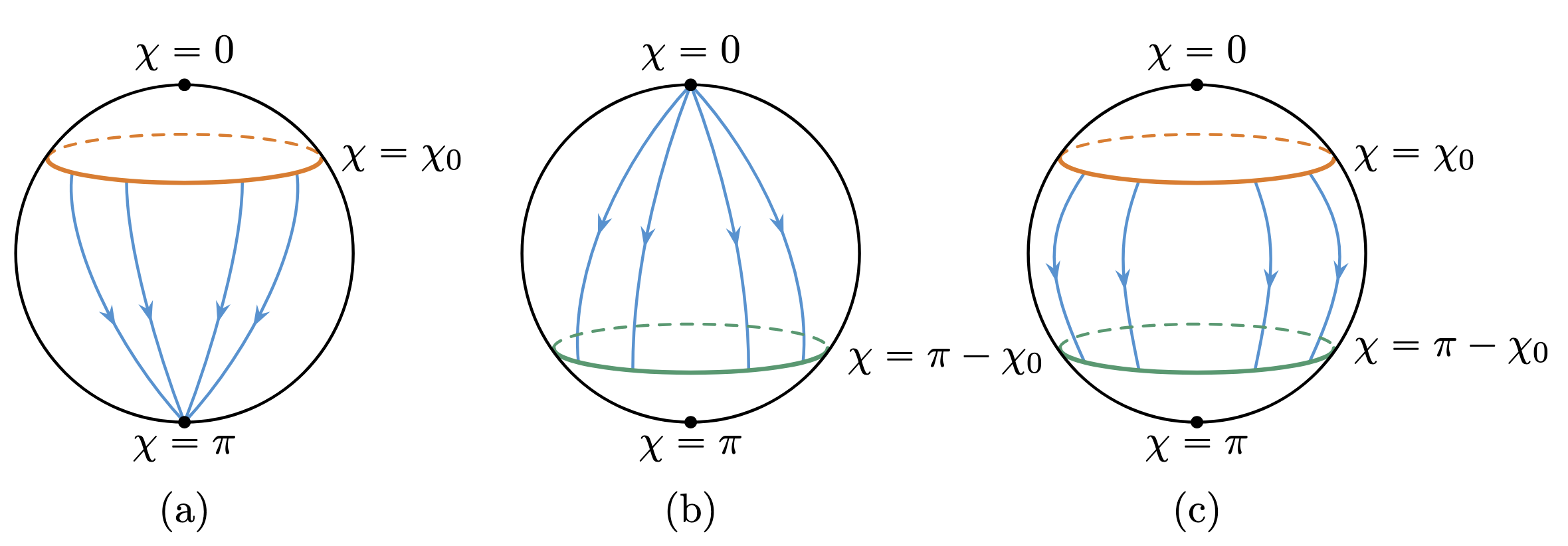}
    \caption{Three configurations of D5$^{\pm}$-branes wrapping $S^4\subset S^5$, with AdS$_5$ directions suppressed.     
    The orientated F-strings (blue) attached to the branes is a heuristic to keep track of the Page charge~$k^{\pm}$ of the branes.  
    The strings are physical flux tubes leaving (entering) the D5-branes to (from) the region beyond the AdS$_5$ boundary, 
    as shown in Fig.~\ref{fig:Flat_BackReact_NearHor}.
    (a) a D5$^+$-brane (orange) with $0<k^+\leq N$; 
    (b) a D5$^-$-brane (green) with $-N\leq k^-<0$; (c) a pair of balanced branes in opposite hemispheres 
    with $0<k^+=-k^-<N$. 
    }
    \label{fig:balanced_branes}
\end{figure}

Recall that the presence of the CS action leads to different notions of charge in this system~\cite{Marolf:2000cb}. 
The CS coupling on the D5-brane induces an F-string Page charge~$k$, which is conserved,  
but depends on the choice of~$C_4$ patch. 
Physically,~$|k|$ counts the dissolved F-strings, while its sign determines their orientation. 
From~\eqref{eq:chikrel} we see that, as~$\chi_0$ varies in~$[0,\pi]$,
we have~$k \in [0, N]$ in the patch N, and~$k \in [-N,0]$ in the patch S.
Thus, a single brane is represented by an~$S^4$ at constant~$\chi_0$ held up by~$k$ F-strings, 
and a label~$\pm$ 
indicating whether the strings emanate from the brane or end on the brane (see Fig.~\ref{fig:balanced_branes}(a),(b)). 

The D5$^+$ with~$k>0$ F-strings couples to the Wilson loop at the boundary in the antisymmetric 
representation $\text{A}_k$ at one end (and~$\overline{\text{A}}_k$ at the other). 
Similarly, the D5$^-$ with~$k<0$ strings couples to
the conjugate antisymmetric representations~$\overline{\text{A}}_{-k}$\footnote{In the~$SU(N)$ theory, 
this is equal to~${\text{A}}_{N+k}$, in agreement with the label of the same brane in the first patch.  
For the~$U(N)$ theory, the two differ by a factor of the det representation.}
at one end (and~$\text{A}_{-k}$ at the other).
The difference between these two types of branes becomes fully clear when we consider the AdS$_5$ space as 
the near-horizon region of D3-branes in 10d flat space (see Fig.~\ref{fig:Flat_BackReact_NearHor}(a),(b)). 
In that case, the strings really end on external D5-branes on one or the other side of 
the D3-branes in the Hanany--Witten-type set-up.

For the pair D5$^+$ at~$\chi_0$ and~D5$^-$ at~$\pi - \chi_0$ with~$\chi_0\le \pi/2$, 
the corresponding~$|k|$ F-strings begin on~D5$^+$ and end on~D5$^-$, with opposite 
worldvolume flux, achieving a perfect balance between the two, with no net charge 
deposited at any point on the boundary  (Fig.~\ref{fig:balanced_branes}(c)).  
In this sense, the pair~D5$^\pm$ is like a brane/anti-brane system. 
However, both members of the pair preserve the same~$\kappa$-symmetry and 
therefore the same background Killing spinors.
In the asymptotic flat space configuration, the two types of branes are simply the same 
D5-brane\footnote{This gives another argument for the mutually-BPS nature of~D5$^\pm$.}
on one or the other side of the stack of D3-branes, which acts as a domain wall in the single 
mutually orthogonal direction.\footnote{Although the context and details are different, the essence 
of our construction, namely the two types of branes arising from two sides of a defect, and 
giving rise to a super-matrix model is closely aligned with~\cite{Mikhaylov:2014aoa}.}
In this sense, $\pm$ is a~$\IZ_2$ topological charge. 

However, the open-string spectra view the two branes differently.
The $++$ and $--$ fluctuations correspond to~$U(m) \times U(m)$ vector multiplets, 
and the $+-$ and $-+$ fluctuations correspond to hypermultiplets.
The macroscopic F-strings stretched between the two branes supply different relative charges 
between the two ends of a string, depending on where they begin and end. 
Further, since the end-points of the strings behave like a quark or an antiquark, they twist the vector 
multiplet spectrum by~$(-1)^F$, while are the hypermultiplet fluctuate around a quark/antiquark pair 
and hence are not twisted. 

At the boundary, the antisymmetric representation~$\text{A}_{|k|}$ coupling to~D5$^+$ is conjugate 
to~$\overline{\text{A}}_{|k|}$ coupling to~D5$^-$. 
The tensor product of these two representations is real and contains a singlet.
The localized index projects on to to this singlet, and does not have any non-trivial insertion at the boundary, 
as consistent with~\cite{Chen:2024cvf}.
The antisymmetric representation naturally leads us to identify the ends of the F-strings as a state of~$N$ 
fermions with occupation/hole number~$|k|$~\cite{Gomis:2006sb, Yamaguchi:2006tq}.
The appearance of fermions is consistent with the~$s$-rule in 
the Hanany--Witten effect~\cite{Hanany:1996ie}, and with the stringy exclusion principle~\cite{McGreevy:2000cw, Grisaru:2000zn}.

Finally, we note that the above D5$^\pm$ giant pairs have maximal size at~$\chi_0=\pi/2$. 
The F-string Page charges carried by these maximal D5$^\pm$ giants are~$k=\pm N/2$.
%\footnote{This charge is calculated in the large-$N$ limit, and it is not sensitive to the quantization of~$k$.} 
On the other hand, the worldvolume electric flux $F_2$,
which is proportional to~$\cos \chi_0$, vanishes for the maximal giants which have $\chi_0=\pi/2$. 
Further, this is the unique wrapping on the $S^5$ where the \textit{brane-source} 
charge $k_{bs} = \frac{2 N}{3\pi} \sin^3{\chi_0}\cos\chi_0$ 
vanishes for a non-degenerate D5$^{\pm}$. 
The corresponding enhancement of symmetry suggests a mechanism of supersymmetric localization of 
the $\frac12$-BPS index to an arbitrary number~$m$ of pairs of extended maximal D5-giants and their fluctuations. 
We discuss some important features of this calculation below, 
postponing the details to~\cite{DowdMurthy2}. 
Along the way, we highlight the similarities and the contrasts between the two mechanisms arising on 
the extended D5-branes and the wrapped D3-branes.

\section*{The symmetries, action, and the single-letter index of the D5-branes}

The~$\frac12$-BPS D5-branes branes preserve the 
supergroup~$OSp(4^*|4) \subset PSU(2,2|4)$~\cite{DHoker:2008wvd}. 
The bosonic subgroup is~$SL(2,\IR) \times SU(2) \times USp(4)_R$.
The~$SL(2,\IR)$ acts on the~AdS$_2$, the~$SU(2)$ rotates the angular directions orthogonal 
to the brane inside~AdS$_5$. In the fermionic sector one has 16 real supercharges transforming 
in the~$({\bf 2},{\bf 2}, {\bf 4})$ under the bosonic subgroup.
The preserved supergroup $OSp(4^*|4)$
is embedded in the $PSU(2,2|4)$ supergroup of spacetime
in the following manner. 
Recall that $psu(2,2|4)$ symmetry algebra includes the Hamiltonian~$H$, 
the angular momenta~$J$, $\widetilde J$, the R-charges~$R_i$, $i=1,2,3$, and 16 (complex) 
supercharges~$Q^I_a$, $\widetilde Q_{I\dot{a}}$,
$I=1,\dots , 4$, $a, \dot{a}=1,2$. 
The D5-branes preserve~$H$, $J+ \widetilde J$, $R_1$, $R_3$. 
The 8 (complex) supercharges preserved by the brane 
are~$q^I_a=\frac{1}{\sqrt{2}}(Q^I_a +\Omega^{IJ}\,\delta_{a}^{\,\dot{a}} \,\widetilde Q_{J\dot{a}})$
and their conjugates~${q^\dagger}^I_a$, where~$\Omega^{IJ}$ is the symplectic form 
defining~$USp(4)_R \subset SU(4)_R$ and ~$\delta_a^{\,\dot{a}} = \mathds{1}_2$ acts on spinor indices.
%defining~$USp(4)_R \subset SU(4)_R$ and ~$\delta_a^{\,\dot{a}} = \mathds{1}_2$ acts on spinor indices.
They obey~$\{q^I_a, {q^\dagger}^I_a \} = \Delta^I_a$, with each~$\Delta^I_a$ 
being a combination of the preserved bosonic charges.
The ground state of the brane obeys~$\Delta^I_a = 0$ for all~$I$ and~$a$, which then 
implies~$J + \widetilde J= 0 $ and $H = R_1 = R_3 =0$. 
We choose the embedding of the branes such that the preserved supergroup contains the 
supercharges that annihilate the states contributing to the $\tfrac12$-BPS index.

The leading contribution to the path integral from the maximal D5 giants comes from their classical action,
which is proportional to their tension times the volume of the wrapped cycle. 
A similar calculation for wrapped D3-branes gives precisely~$N$, which is interpreted as the ground state energy. 
In contrast, the non-compactness of D5-branes requires a regulator and boundary terms~\cite{Drukker:2005kx}. 
Upon implementing these in a manner consistent with the~AdS$_2$ symmetries, 
one can define an effective regularized volume.  
Importantly, this depends on the global structure of the branes. 
In the disk topology~\cite{Sen:2008vm, Faraggi:2011ge}, this regularized action is non-zero 
and scales as~$N \sqrt{\lambda}$. This is puzzling since the GGE is independent of~$\lambda$. 
In fact, the corresponding regularized volume for the strip or annulus topology, 
relevant to us here, vanishes~\cite{Drukker:2000ep,Semenoff:2002kk}. 
Thus, the classical action of our D5-branes  is trivially independent of~$\lambda$. 
This is consistent with~$H=0$ as mentioned above.

The supersymmetry algebra shows that 
the~$R=\frac12(R_1+R_3)$ of the ground state of the D5-brane also vanishes. 
Thus, unlike in the case of the wrapped D3 giants~\cite{Eleftheriou:2023jxr,Eleftheriou:2025lac}, 
the origin of the~$q^{mN}$ term in the GGE is not the ground state energy or charge of the brane.
Instead, it comes from the bulk dual of the Berezinian, which is a non-perturbative effect on the D-brane. 

Before discussing that, 
we turn to the index of the perturbative quadratic fluctuations on the brane. 
This is the bulk analogue of the index calculation of~\cite{Gang:2012yr} but with a pair of conjugate 
Wilson loops/branes. As in~\cite{Eleftheriou:2023jxr,Eleftheriou:2025lac}, the graviton fluctuations 
and the open-string fluctuations factorize at the quadratic level. 
The gravitons lead to the factor~$Z_\infty^f$
in~\eqref{def:supGGE}, and the open-string fluctuations localize to the eigenvalues of 
the holonomies~$V$, $W$ on~D5$^+$ and~D5$^-$, respectively. 
We then need to calculate the one-loop determinant of the quadratic fluctuations around the holonomies. 
This reduces to a diagonalization problem of the brane fluctuations, which has been studied 
in~\cite{Faraggi:2011bb,Faraggi:2011ge}. 
The effective single-letter index can be read off as a trace over these diagonal modes. 
The result is that all the fluctuations for a given value of~$R$ are paired,
except for one family of modes~$\eta_{_\ell}$, $\ell=1,2,3,\dots$, which preserve half the 
supersymmetry of the brane theory and have~$R=\ell$.\footnote{The maximal D3 giants have the 
property that the physical quadratic fluctuations~\cite{Gautason:2024nru} appear with the wrong 
sign of~$R$-charge~\cite{Lee:2024hef}. In~\cite{Eleftheriou:2025lac}, it was shown how 
to treat this issue in the finite-$N$ theory using a~$Q$-exact deformation. 
In contrast, the maximal D5 giants have vanishing R-charge.}

The modes~$\eta_\ell$ are a subset of the KK harmonics 
on the~$S^4$ of the field~$\eta$, 
which itself is a combination of the scalar fluctuations along the~$S^5$ and the gauge field
along~AdS$_2$.
The single-letter trace of these modes is easily calculated to be~$q/(1-q)$, up to an overall sign.
The sign is fixed by the twist of~$\eta$ by~$(-1)^F$, due to which the $++$ and $--$ fluctuations effectively become 
anti-commuting, while the~$+-$ and~$-+$ fluctuations remain commuting.
Upon putting all this together, we obtain the integral over the super-UMM with the action 
governed by~$f^!$ as the single-letter trace, precisely as in~\eqref{eq:ffshrk}.

\section*{D3-branes and Berezinians \label{sec:D3Ber}}

We now explain how the Berezinian insertion in the $U(m|m)$ matrix model~\eqref{def:supGGE} 
admits a natural interpretation in terms of the boundary D3-branes  responsible for the background 
five-form flux. Similar ideas have been put forward in~\cite{Gopakumar:2022djw} in the context of 
Hermitian matrix models arising in topological string theory.

Upon introducing the fugacity~$\fugN$ that couples to~$N$, the summation of the Berezinian 
insertion over all $N$ (at constant~$m$ and~$|\fugN|<1$) leads to 
\be \label{eq:PeBer}
\begin{split}
\sum_{N=0}^\infty \fugN^N \, \bigl(\,\Ber\limits_{m|m} \breve{U}\bigr)^{N}
& \; = \; \frac{1}{1- \fugN \, \Ber\limits_{m|m}\breve{U}} \\
& \; = \; \exp \Bigl(\,\sum_{n=1}^{\infty}\frac{1}{n} \, 
\fugN^n \, \Ber\limits_{m|m}\bigl(\,\breve{U}^n\bigr)\Bigr)\,.
\end{split}
\ee
The right-hand side is naturally identified as arising from an additional contribution of $\fugN \, \Ber\limits_{m|m}\breve{U}$ 
to the single-letter index~\eqref{def:supGGE} in the grand-canonical ensemble.

More precisely, the plethystic exponential in~\eqref{eq:PeBer} suggests an effective bosonic field~$B^\dagger$, 
carrying charge +1 under an operator~$\widehat N$ that measures D3-brane charge, 
neutral under the ordinary superconformal fugacities, and transforming in 
the~$(\det_m,\overline{\det_m})$ representation of~$U(m)\times U(m)$, leading 
to~$\det_m V / \det_m W = \Ber_{m|m}\breve{U}$.
Rather than being an ordinary fluctuation within a fixed-rank theory, this field interpolates 
between the Hilbert space of states of successive ranks, 
\be
B^\dagger:\mathcal H_N\rightarrow\mathcal H_{N+1}\,.
\ee
While the meaning of changing~$N$ is not clear in the near-horizon description, 
it has a simple interpretation in the 
underlying flat-space brane construction.
Recall that the AdS$_5\times S^5$ background arises as the near-horizon geometry of~$N$ coincident 
D3-branes. 
The boundary operator~$B^\dagger$ on the D5-brane worldvolume brings in an additional D3-brane 
from asymptotic flat space onto the stack,
weighted by the fugacity~$\fugN$.

\begin{figure}
    \centering
    \includegraphics[width=0.9\linewidth]{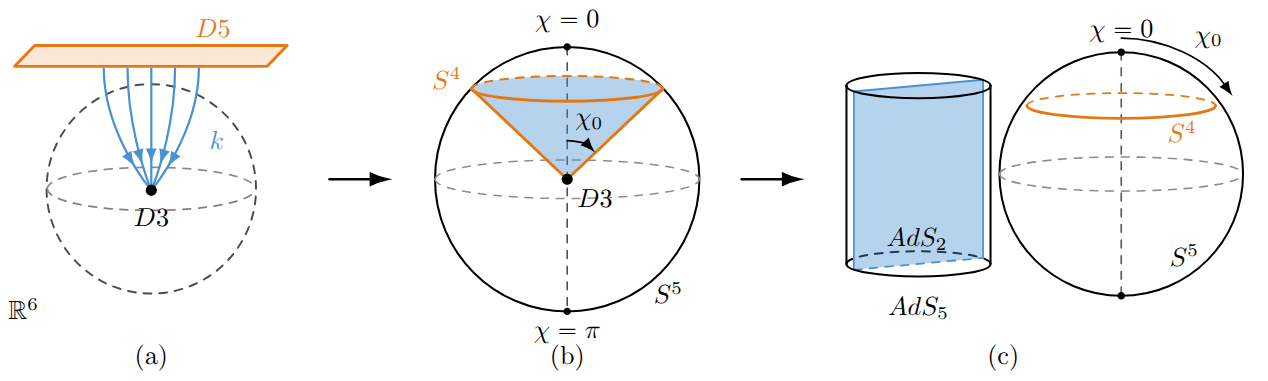}
    \caption{Three descriptions of the D5$^+$--$k$F--$N$D3 system in Type IIB string theory. 
    (a) \textit{10d flat space}: The D3 stack spans $\mathbb{R}^{1,3}$, while the orthogonal D5 
    spans $\mathbb{R}^{1,5}$, with $k$ F-strings (blue) connecting them. (b) \textit{Strings dissolve into D5s}: 
    Near the D3 stack, the strings deform the D5 into a conical BIon spike ending on the D3s, with 
    opening angle $\chi_0(k)$ given by~\eqref{eq:chikrel}. (c) \textit{Near-horizon limit}: The D3 
    radial distance becomes the AdS$_5$ radial coordinate, while the BIon spike extends along 
    an AdS$_2$ subspace of the D5 worldvolume. 
    The~D5$^-$ brane has similar descriptions with the difference that it sits below the stack of D3s in~(a).
    }
    \label{fig:Flat_BackReact_NearHor}
\end{figure}

This interpretation is further supported by the Hanany--Witten effect (see Fig.~\ref{fig:Flat_BackReact_NearHor}). 
Consider a system of D3- and D5-branes in 10d flat space with eight Neumann--Dirichlet (ND) directions, 
initially with no F-strings stretched between them. 
In the absence of such strings, the D5-branes would naively disappear from the near-horizon description 
following the backreaction of the D3-branes. 
However, when D3- and D5-branes cross along their common transverse direction, 
F-strings connecting them are created~\cite{Banks:1997zs,Bachas:1997kn},
as consistent with the Hanany--Witten effect. 
These strings source electric flux on the D5 worldvolume, producing BIon-like spikes extending 
towards the D3-branes~\cite{Gibbons:1997xz, Callan_1998}. 
In the decoupling limit, these spikes survive in the backreacted geometry 
as the D5-branes that extend in the radial direction ending on the boundary of AdS$_5$. 

\section*{Discussion}

The GGE~\eqref{def:supGGE} arises in the bulk by identifying the $U(m|m)$ super-UMM  
as the index of~$m$ pairs of extended D5-branes. 
This extends the discussion of open-closed-open triality in string theory from 
perturbative observables~\cite{Gopakumar:2022djw, Gopakumar:2024jfq,Mazenc:2026yrm} 
to thermal-type traces. 

Our bulk interpretation of the GGE holds in a regime of parameter space in which fluctuations of 
bulk geometry are suppressed. It would be interesting to interpret the GGE~\eqref{def:supGGE} 
in a regime where all branes have backreacted, similar to~\cite{Deddo:2024liu} for the case of the 
wrapped D3-branes. A natural guess is to use the bubbling geometries proposed in~\cite{Yamaguchi:2006te,DHoker:2007mci}.
It would also be interesting to relate our discussion of path integral quantization to the perspective 
of geometric quantization~\cite{Biswas:2006tj,Budzik:2026lky}. 

A striking feature of the GGE lies in the fact that it accounts for black-hole degrees of freedom 
without the need to incorporate them as separate saddles~\cite{Murthy:2020scj,Murthy:2022ien}. 
It is therefore very interesting to extend the ideas discussed here to indices with less supersymmetry 
and, in particular, to the~$\frac{1}{16}$-BPS index, which captures supersymmetric black holes, 
and to the thermal-type trace~\cite{Budzik:2026vqe}. 
Along these lines we find something interesting: the~($\frac18$-BPS) Schur index of the same 
extended D5-branes that we study in this Letter has~$f^!(q) = -\frac{2q}{1-q}$. 
Remarkably, this corresponds precisely to the GGE of the Schur index of~$\CN=4$ SYM, which 
has single-letter trace~$f(q)=\frac{2q}{1+q}$. 
(A similar observation holds for multiple fugacities.) The details will appear in~\cite{DowdMurthy2}. 
This seems to suggest that the Schur index also localizes to the~$\frac12$-BPS brane pairs 
we have found here. 

Perhaps the most interesting feature of our analysis is the physical relation of our system to the grand-canonical 
ensemble in~$N$. From the mathematical point of view, it is a standard and powerful technique to 
package a sequence of partition functions into a grand-canonical generating function.
In recent years, multiple clues have emerged that point to the grand-canonical ensemble in~$N$ 
in holography~\cite{Eberhardt:2021jvj, Aharony:2024fid,Gautason:2025plx,Bobev:2026gir,BenettiGenolini:2026cyc,vanMuiden:2026lno}. 
However, its precise physical interpretation is still not fully clear. 
We hope that our finite-$N$ results help to clarify this point. 
Finally, it is tempting to speculate that the physical mechanism discussed in this Letter may also be 
relevant in the recent ideas about averaging over~$N$~\cite{Liu:2025ikq,Kudler-Flam:2026nzz}.

\begin{acknowledgments}
We thank D.Anninos, K.Budzik, N.Drukker for useful conversations. 
S.M.~acknowledges the support of the STFC UK grant ST/X000753/1. 
E.D.~is supported by the studentship grant Ref.~STFCDTP2405 of the STFC Doctoral Training Partnership.
\end{acknowledgments}

\section*{Use of AI tools.} After the authors had carried out the main analysis and calculations, 
Anthropic’s Claude (Claude Opus 5.5) was used to refine arguments, check calculations, and help 
with drafting and auditing. The authors take full responsibility for the content of this paper.

\bibliographystyle{apsrev4-1}

%\bibliography{GGEPaperShortJournal}


\end{document}